\documentclass[aps,prc,10pt,floatfix,twocolumn,showpacs,superscriptaddress,footinbib]{revtex4-1}

\usepackage{graphicx}
\usepackage{xcolor}
\usepackage{dcolumn}
\usepackage{bm}
\usepackage{enumerate}
\usepackage{amsmath}

\usepackage[normalem]{ulem}  

\begin{document}
\lefthyphenmin=2
\righthyphenmin=3

\title{Confirmation of the spherical-like $\gamma$-soft spectra in the normal states of $^{110,112,114}$Cd}

\author{Guo-quan Jiang}
\email{604550179@qq.com}
\affiliation{College of Science and Technology, Ningbo University, Ningbo 315300, People's Republic of China}

\author{Suo-chang Jin}
\email{18243725176@163.com}
\affiliation{Department of Physics, College of Science, Yanbian University, Yanji, Jilin 133002, People's Republic of China}

\author{Tie Wang}
\email{twang@ybu.edu.cn}
\affiliation{Department of Physics, College of Science, Yanbian University, Yanji, Jilin 133002, People's Republic of China}

\author{Tao Wang}
\email{suiyueqiaoqiao@163.com}
\affiliation{College of Physics and Engineering Technology, Tonghua Normal University, Tonghua 134000, People's Republic of China}

\date{\today}

\begin{abstract}
The newly proposed spherical-like $\gamma$-soft spectra are further tested for the selected higher-lying normal states in $^{110,112,114}$Cd up to the $12_1^+$ state. The comparison emphasizes the relative positions of the levels and the overall arrangements of the bands.  The calculations reproduce the level features and the main relative E2 transition strengths, and also reproduce the main descending, staircase-like outlines formed by the related experimental levels. The most consistent comparison is provided by $^{112}$Cd. The adjacent $^{110}$Cd and $^{114}$Cd retain the same main organization. The nearly perfect fitting effect confirms the spherical-like $\gamma$-soft interpretation of $^{110,112,114}$Cd.
\end{abstract}

\maketitle

\section{Introduction}

The interacting boson model (IBM) describes the collective states of even-even nuclei in terms of correlated valence-nucleon pairs represented by $s$ and $d$ bosons with angular momenta $L=0$ and $L=2$, respectively \cite{Arima1975,Iachello1987}. The six single-boson states span the fundamental representation of the U(6) group. Its familiar U(5), SU(3), O(6), and $\overline{\textrm{SU(3)}}$ dynamical symmetry limits provide descriptions of spherical vibration, prolate rotation, conventional $\gamma$-soft rotation, and oblate rotation respectively \cite{Arima1978,Cejnar2010}. In the geometric model of Ref. \cite{Wilets1956}, conventional $\gamma$ softness is associated with a potential independent of the triaxial deformation parameter $\gamma$. This classification has supplied useful connections between the regularities of nuclear spectra and their collective interpretations, and provides convenient descriptions of various shape phase transitions in nuclei \cite{Casten06,Casten07,Fortunato21,Iachello04,Wang08,Jolie01,Jolie03}.

\begin{figure}[tbp]
\includegraphics[width=\columnwidth]{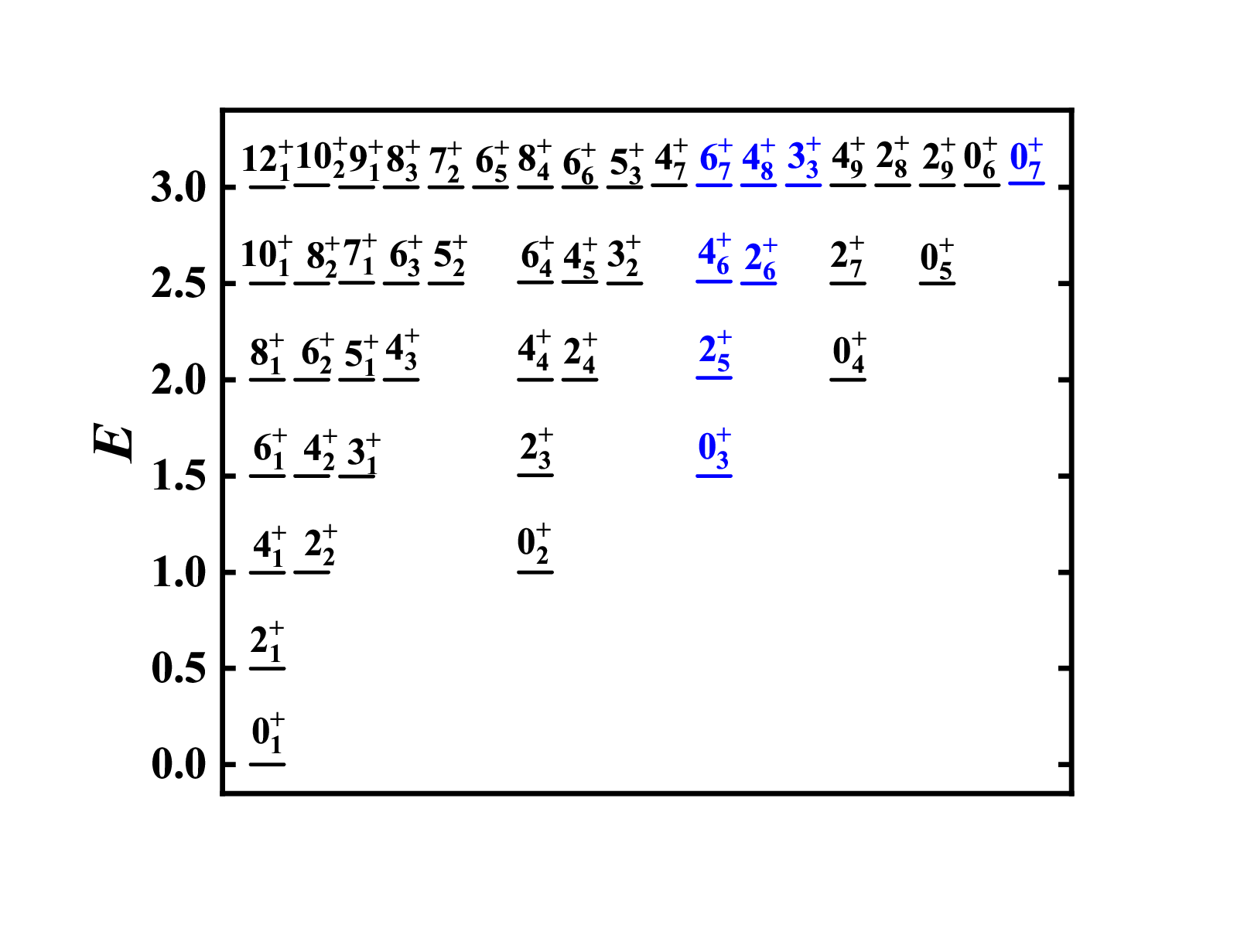}
\caption{Partial low-lying spectra of the simple harmonic phonon excitations for $N=8$. The purpose of such an arrangement is to compare with the new spherical-like $\gamma$-soft spectra studied later (take the energy of the $0_{2}^{+}$ state as the unit).}
\label{fig:1}
\end{figure}

In the U(5) symmetry limit, the levels are organized according to the number of the excited quadrupole phonons, and the excitations corresponding to different phonon numbers are equally spaced. Therefore, the low-lying spectra exhibit distinctive features that make them easy to identify. Fig. \ref{fig:1} shows the partial low-lying phonon spectra up to six phonon excitations (the highest-spin state is the $12_{1}^{+}$ state). The two-phonon group contains the $4_{1}^{+}$, $2_{2}^{+}$ and $0_{2}^{+}$ states, and the three-phonon group contains the $6_{1}^{+}$, $4_{2}^{+}$, $3_{1}^{+}$, $2_{3}^{+}$ and $0_{3}^{+}$ states. The occurrence of these two groups is a characteristic signature of spherical quadrupole vibrations. Approximately equally spaced groups in the Cd isotopes therefore appeared to offer a natural example of spherical vibrational motion \cite{Cejnar2010,Heyde2011,Heyde2016}.

The Cd puzzle arose when the electromagnetic properties were examined as carefully as the excitation energies \cite{Heyde2011,Heyde2016,Garrett2008,Garrett2010,Garrett2012,Batchelder2012,Garrett2018,Garrett2019,Garrett2020}. A resemblance to the phonon spectrum does not ensure that the states have the corresponding transition strengths \cite{Heyde2016,Garrett2018}. The key experimental finding is that the Cd isotopes have similar level schemes and E2 transition patterns. For the Cd isotopes, shape coexistence can occur, which has affected our understanding of the normal states of the Cd nuclei. After the experimental studies of the $^{110}$Cd nucleus revealed weak coupling between the normal states and the intruder states, it is recognized that the normal states of the Cd nucleus are actually not the phonon excitations of a spherical shape \cite{Garrett2012}. Then it was found that the expected normal $0^+$ state of the group containing the $6_1^+$, $4_2^+$, $3_1^+$, and $2_3^+$ states was absent in $^{120}$Cd \cite{Batchelder2012}. The absence of the $0^+$ state near the normal three-phonon group has also been discovered for $^{112}$Cd \cite{Garrett2019,Garrett2020}. The $0^{+}$ state previously thought to be excited by three phonons is actually the band-head of the second intruder states. Thus, the problem concerns the identification of more collective excitations, rather than a small departure from the phonon spectra. A correct explanation must connect the energy groups, the $0^+$ states near the $6_1^+$, $4_2^+$, $3_1^+$, and $2_3^+$ states, and the electromagnetic transitional B(E2) values.

\begin{figure}[tbp]
\includegraphics[width=\columnwidth]{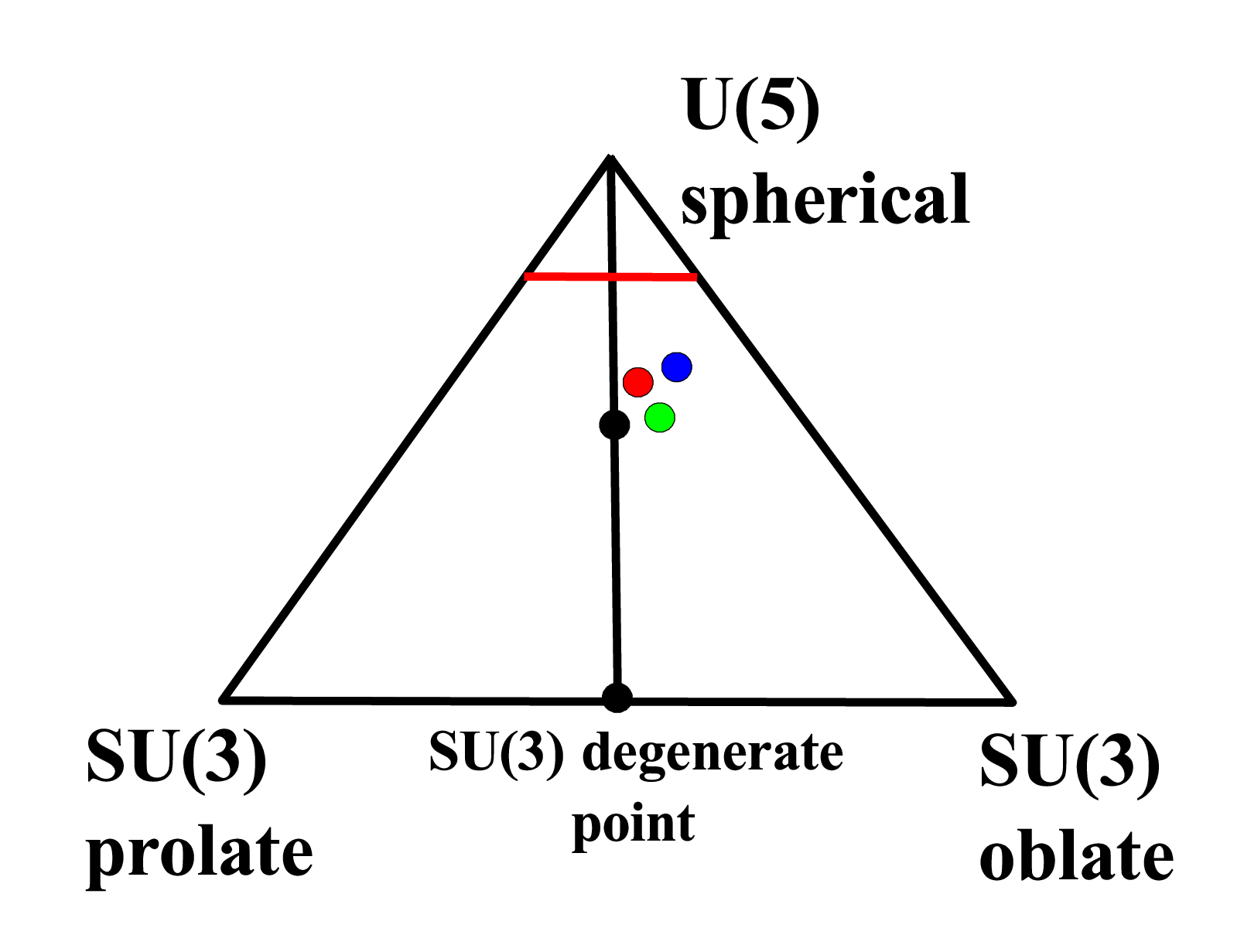}
\caption{Schematic shape triangle in the SU3-IBM \cite{Fortunato2011}. Between the SU(3) prolate-oblate shapes, there is the SU(3) degenerate point. Between the U(5) symmetry limit and the SU(3) degenerate point, there is the black point denoting the new spherical-like $\gamma$-soft rotation. The region above the red horizontal line represents the spherical shape. The red, green, and blue points denote the locations of the parameters for $^{110}$Cd, $^{112}$Cd, and $^{114}$Cd, respectively. All three fitted points lie below the spherical range, near the new spherical-like $\gamma$-soft location.}
\label{fig:2}
\end{figure}

\begin{figure}[tbp]
\includegraphics[width=\columnwidth]{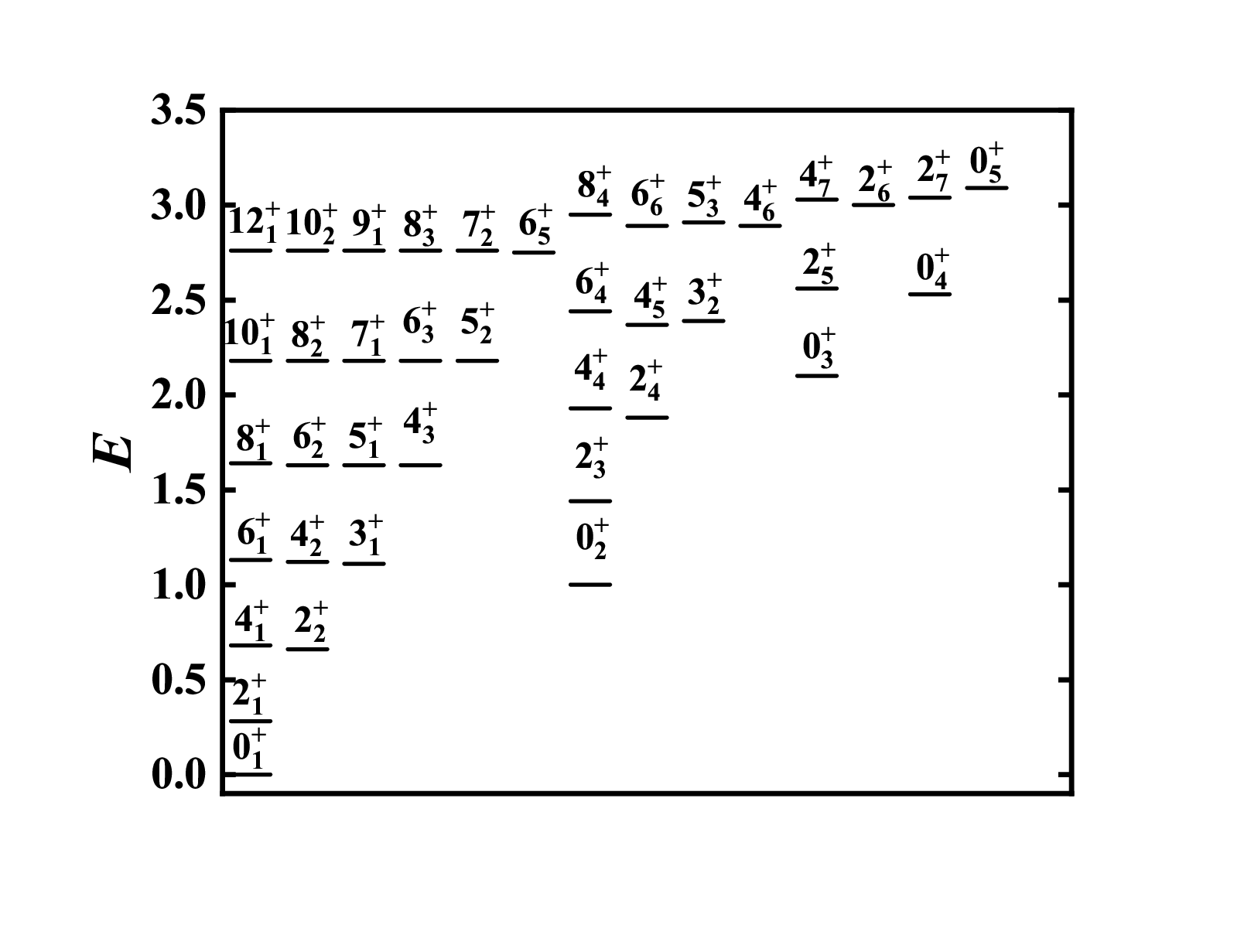}
\caption{Partial low-lying spherical-like $\gamma$-soft spectra for $N=8$ (take the energy of the $0_{2}^{+}$ state as the unit). The analogous spherical-like spectra for $N=6$ and $N=7$ are shown in Fig. 2 (bottom) in Ref. \cite{Wang24} and Fig. 1 in Ref. \cite{WangPd2025}, respectively.}
\label{fig:3}
\end{figure}

SU(3) symmetry has long played an important role in the studies of nuclear structure \cite{Elliott1958a,Kota20,Bonatsos23,VandenBerghe1985,Smirnov2000,Zhang2014}. Recently, inspired by the Cd puzzle \cite{Heyde2016,Garrett2018}, Wang introduced the SU(3) higher-order interactions into the IBM (SU3-IBM) and found a new collective mode of the spherical-like $\gamma$-soft rotation \cite{Wang26}. The essential construction connects the U(5) symmetry limit with the SU(3) degenerate point generated by the competition between the SU(3) second- (prolate shape) and third-order (oblate shape) Casimir operators \cite{Fortunato2011,Zhang2012,Wang2022}, see Fig. \ref{fig:2}. For this reference location, the $4_1^+$, $2_2^+$ and $0_{2}^{+}$ states are nearly degenerate, and the $6_1^+$, $4_2^+$, $3_1^+$ and $2_{3}^{+}$ states are also nearly degenerate, see Fig. \ref{fig:3}. The normal $0_3^+$ state is shifted out of the group containing the $6_1^+$, $4_2^+$, $3_1^+$, and $2_3^+$ states and into the next group, which contains the $8_1^+$, $6_2^+$, $5_1^+$, $4_3^+$, $4_4^+$, and $2_4^+$ states. The resulting spectra resemble the spherical vibration in their low-lying groups, while their E2 transition patterns exhibit $\gamma$-soft features \cite{Wang2022,WangCd2025,WangPd2025}.

SU(3) higher-order interactions have also been used to study the B(E2) anomaly along the yrast band \cite{Wang2020,Zhang2022,Wang231,Zhang2024,Pan24,Teng251,Zhang252,Cheng25,Teng255,Zhang26,Wang261,Teng254,Teng253,Teng261,Teng26,Jin27}, the asymmetric prolate-oblate shape transition in the Hf-Hg region \cite{WangShape2023} and the Xe nuclei \cite{Teng25}, and the E(5)-like spectra of $^{82}$Kr \cite{Zhou2023}, the small triaxiality in the large-deformed nuclei $^{154}$Sm \cite{Zhou261} and $^{166}$Er \cite{Zhou262}, the O(6)-like $\gamma$-soft spectra in $^{196}$Pt \cite{Wang24,Zhou271,Zhou272}, and the boson number odd-even effect of the oblate nuclei $^{198-204}$Hg (this effect can only exist in the SU3-IBM) \cite{WangHg}. These findings indicate that the SU(3) symmetry dominates the quadrupole deformations in medium- and heavy nuclei---a new SU(3) collective structure that was not expected to be significant in previous treatments of proton-neutron interactions. The proxy-SU(3) symmetry proposed for nuclear shells in Refs.~\cite{Bonatsos23,Bonatsos171,Bonatsos172} may be relevant to this collectivity.

Then the normal states of $^{108-120}$Cd were first investigated systematically using the new spherical-like $\gamma$-soft spectra, and the anomalous evolutionary trend in the electric quadrupole moment in the $2_{1}^{+}$ state has been observed \cite{WangCd2025}. This study preliminarily confirms the widespread presence of the new type of the spherical-like $\gamma$-softness in the Cd nuclei, rather than the phonon excitations of the spherical shape. However, the analysis still focuses on the low-lying energy levels and therefore cannot fully determine the new $\gamma$-soft collective mode. Other theoretical descriptions of the Cd nuclei have also been investigated \cite{Garrett2019,Garrett2020,Leviatan2018,Gavrielov2023,Nomura2018,Nomura2022}.

The subsequent analysis of $^{106}$Pd \cite{WangPd2025} addressed the higher energy groups of the proposed mode, in which the coupling between the normal states and the intruder states can be ignored, and the normal states can be unequivocally identified as the new spherical-like $\gamma$-soft excitation mode. In particular, $^{106}$Pd supports a comparison up to the $10_1^+$ state and a confirmation of the approximate two-times relationship between the energies of the first two excited normal $0^+$ states. Its significance is that the lowest groups of levels show only part of the characteristics of the new pattern, and a comparison of the higher groups of levels is also needed. The higher groups include several angular momenta and additional $0^+$ states, and therefore impose more restrictive conditions on the interpretation. The study of $^{106}$Pd also emphasizes the need to distinguish normal and intruder $0^+$ levels before using this relationship. It provides a useful neighboring example for the Cd isotopes without requiring configuration mixing.

In the present work, the normal states of $^{110,112,114}$Cd are studied up to the $12_1^+$ state, with the excitation energy of the normal $0_3^+$ state constrained to be approximately twice that of the normal $0_2^+$ state (two-times relationship in \cite{WangPd2025}).  Our main question is whether the relative positions within the bands and between their related members preserve the new spherical-like $\gamma$-soft organization at higher excitation. The normal $0^+$ states are treated as important constraints, while the higher groups test the resulting spectral shape. In the experimental schemes, related levels form broadly descending, staircase-like outlines rather than exact horizontal multiplets. Describing this organization together with the $0^{+}$ states is the main significance of the extension. The B(E2) values and the $Q_{2^{+}_{1}}$ values of the low-lying states are also calculated for each nucleus to examine the relative transition strengths and the anomalous evolutional trend of the quadrupole moment. The $^{112}$Cd spectra are discussed first and in detail, followed by $^{110}$Cd and $^{114}$Cd, and their approximate positions in the SU3-IBM shape triangle. Configuration mixing (single or multiple) is reserved for the subsequent improvement of this normal-state description.

\section{New spherical-like $\gamma$-softness}

Fig. \ref{fig:3} shows the partial typical spherical-like $\gamma$-soft spectra as the reference paradigm for $N=8$, which is the boson number of $^{112}$Cd. The first characteristic is the presence of the low-lying $4_1^+$, $2_2^+$, and normal $0_2^+$ states similar to the two-phonon group of the spherical vibrator. The $4_1^+$ and $2_2^+$ states are particularly close in energy. The $0_2^+$ state belongs to this low-energy organization, but need not be exactly degenerate with the pair. The resemblance to the spherical vibration therefore concerns the arrangement of the levels, not the equality of all their energies.

The second characteristic is more restrictive. The next group contains the $6_1^+$, $4_2^+$, $3_1^+$, and $2_3^+$ states, but does not contain the normal $0_3^+$ state expected in the three-phonon excitation. Instead, the $0_3^+$ state is displaced toward the higher group associated with the $8_1^+$, $6_2^+$, $5_1^+$, $4_3^+$, $4_4^+$, and $2_4^+$ states. Its energy is approximately twice that of the $0_2^+$ state. This is the key two-times relationship emphasized in the study of $^{106}$Pd \cite{WangPd2025}. Compared with the phonon excitations, up to the $8_{1}^{+}$ state and the other members of its group, the $0_{3}^{+}$ and $2_{5}^{+}$ states in Fig. \ref{fig:1} are absent from their original groups. Thus the levels must be considered together when distinguishing the new spectrum from that of the spherical vibrator.

\begin{figure}[tbp]
\includegraphics[width=\columnwidth]{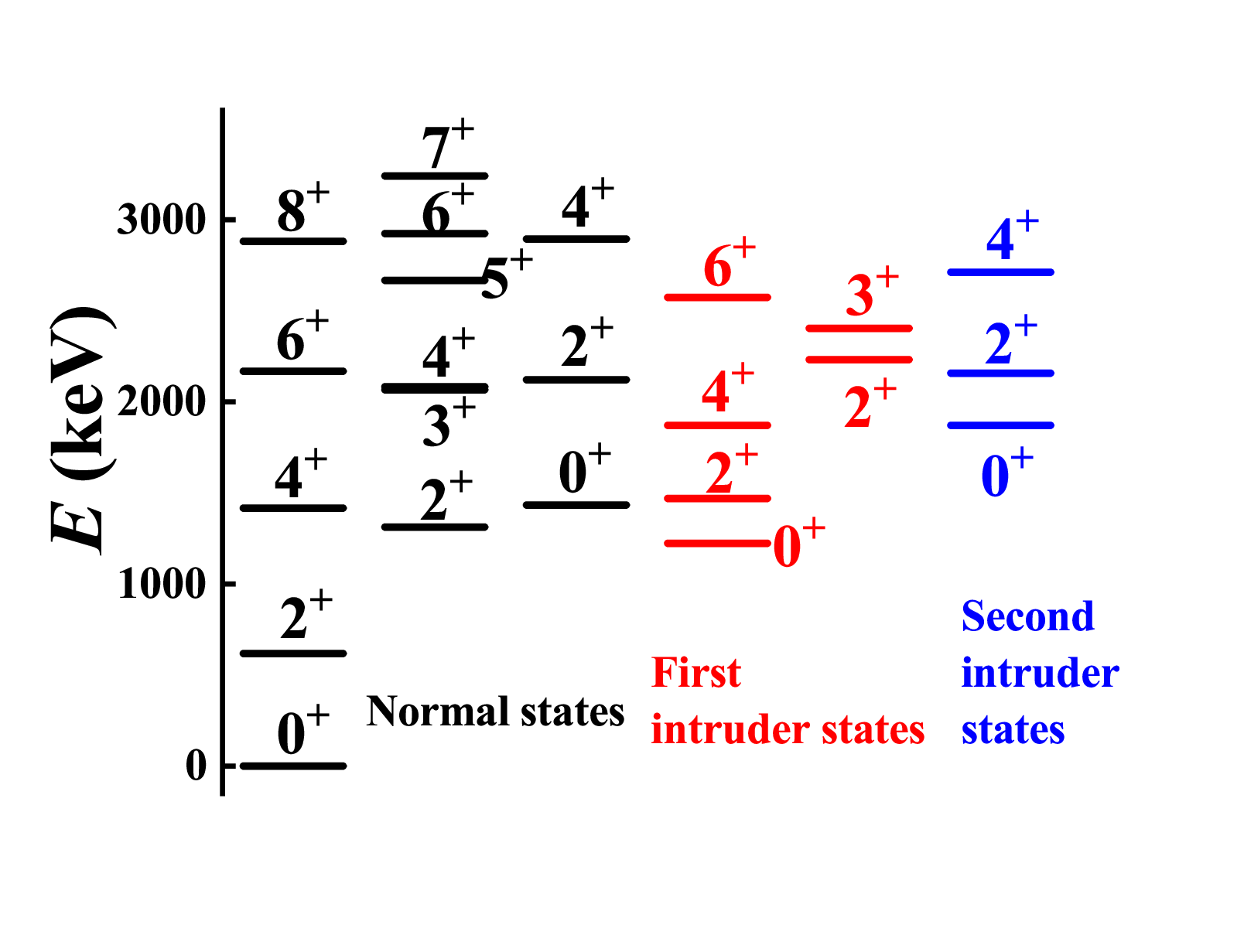}
\caption{Selected experimental low-lying levels of $^{112}$Cd, organized as the normal states (black), the first intruder structure (red), and the second intruder structure (blue) \cite{Garrett2019,Garrett2020}.}
\label{fig:4}
\end{figure}

In order of increasing energy in the spherical-like $\gamma$-soft spectra, the first group contains the familiar $4_{1}^{+}$, $2_{2}^{+}$ and $0_{2}^{+}$ states, the second group contains the $6_1^+$, $4_2^+$, $3_1^+$, and $2_3^+$ states, and the third group contains the $8_1^+$, $6_2^+$, $5_1^+$, $4_3^+$, $4_4^+$, $2_4^+$ and $0_{3}^{+}$ states. At higher energies, the fourth group contains the $10_1^+$, $8_2^+$, $7_1^+$, $6_3^+$, $5_2^+$, $6_{4}^{+}$, $4_{5}^{+}$, $3_{2}^{+}$, $2_{5}^{+}$ and $0_{4}^{+}$ states and the fifth group contains the $12_1^+$, $10_2^+$, $9_1^+$, $8_3^+$, $7_2^+$, $6_5^+$, $8_{4}^{+}$, $6_{6}^{+}$, $5_{3}^{+}$, $4_{6}^{+}$, $4_{7}^{+}$, $2_{6}^{+}$, $2_{7}^{+}$ and $0_{5}^{+}$ states. The relative positions of these groups and the excited normal $0^+$ states are therefore also needed to test the characteristics of the new pattern at higher energies. The study of $^{106}$Pd stresses that the lowest groups provide only a partial test of the proposed mode \cite{WangPd2025}. Examining the associated higher groups up to the $12_1^+$ state in the Cd nuclei provides a further test of the new spherical-like $\gamma$-soft excitations, as in $^{106}$Pd \cite{WangPd2025}.

The normal-state comparison with the experimental data starts from the discrimination of the normal states and the intruder structures. Shape coexistence in the Cd isotopes has long been investigated and confirmed \cite{Cohen1960,Meyer1977}, and broader discussions are given in Refs. \cite{Heyde2011,Garrett2022,Bonatsos,Otsuka24,Bijker}. Earlier descriptions considered strong mixing between the normal states and the intruder states because the normal states do not possess the phonon excitation modes of the spherical shape \cite{Heyde1982,Deleze1993a,Deleze1993b}, whereas later experiments found the coupling is in fact weak \cite{Garrett2012}. Fig. \ref{fig:4} shows the selected low-lying states of $^{112}$Cd with the organization adopted in Refs. \cite{Garrett2019,Garrett2020}. The black levels form the normal sequence, while the red and blue levels belong to the first and second intruder structures. The experimental work of Refs. \cite{Garrett2019,Garrett2020} supplies important B(E2) transitional evidence for the collective intruder sequences with the $0_{4}^{+}$ state as the bandhead. For the higher comparison, levels are selected from the observed experimental spectra and arranged into corresponding sequences, following the earlier Cd and Pd analyses \cite{WangCd2025,WangPd2025}. The displayed experimental schemes are these selected levels, not complete level schemes. The distinction between the normal states and the intruder states follows Ref. \cite{WangCd2025}. Configuration mixing between them will be considered in future calculations.

\begin{figure}[tbp]
\includegraphics[width=\columnwidth]{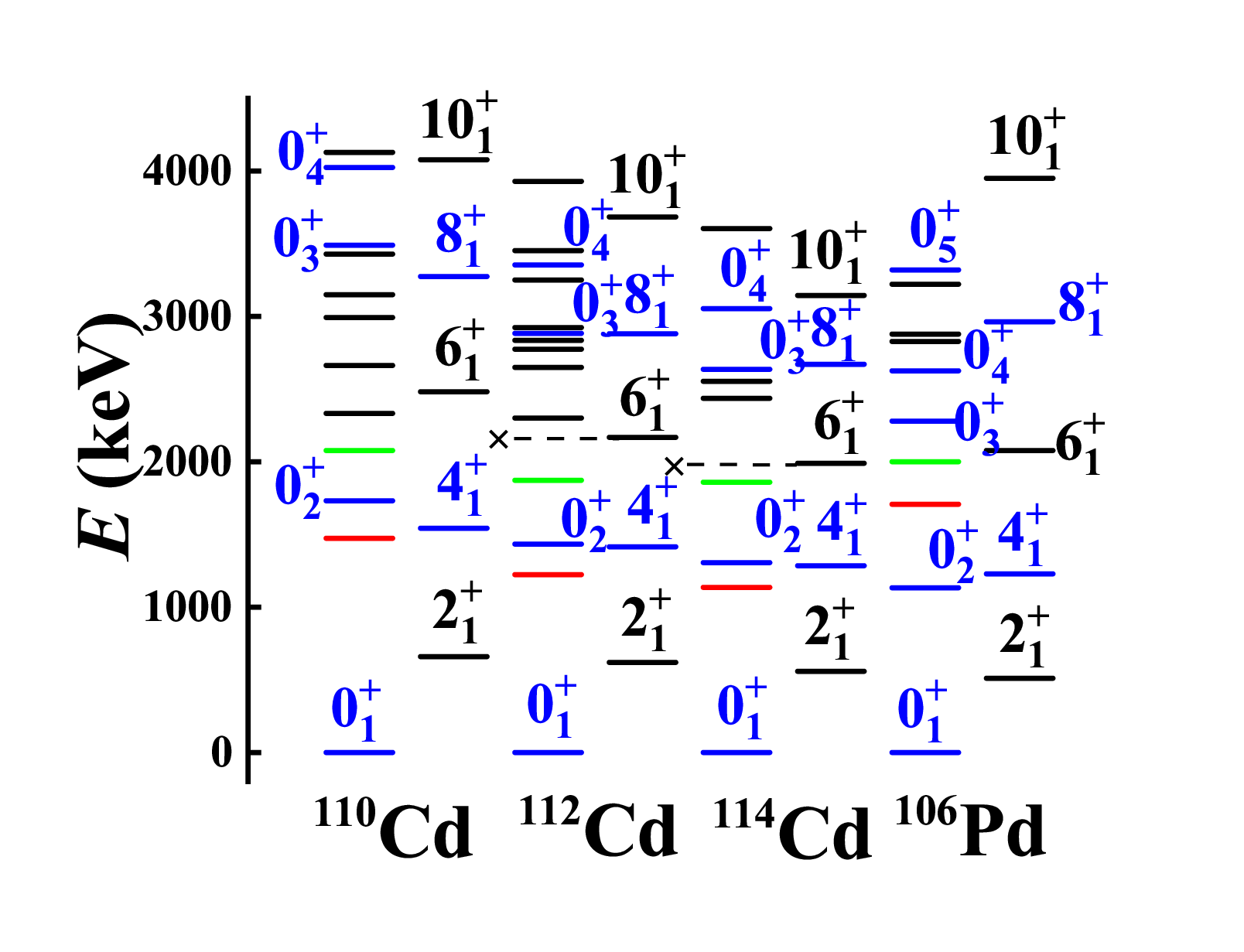}
\caption{Comparison of selected experimental levels in $^{110-114}$Cd and $^{106}$Pd. Blue levels emphasize the sequence of selected normal $0^+$ states and representative even-spin levels; black levels show additional members of the comparison. Red and green levels mark the two excluded candidates for intruder $0^+$ states. The crossed dashed positions in the Cd schemes indicate the absence of an assigned normal $0^+$ state near the group containing the $6_1^+$ state. Experimental levels are taken from Refs. \cite{Deleze1993a,Pignanelli,Blasi,Garrett2007,Bandy,Avignone,N110,N112,N114,N106}.}
\label{fig:5}
\end{figure}

Fig. \ref{fig:5} compares this arrangement of the $0^{+}$ states and the ground band states in $^{110-114}$Cd and the neighboring nucleus $^{106}$Pd. In the Cd nuclei, the first excited normal $0_{2}^+$ state accompanies the low-lying $4_1^+$ state, whereas the next normal $0_{3}^+$ state is moved to a higher position, at approximately twice the excitation energy of the $0_{2}^{+}$ state and near the $8_{1}^{+}$ state. When the first (red) and second (green) intruder $0^{+}$ states are selected out, it is obvious that there is no normal $0^+$ state between the normal $0_{2}^{+}$ and $0_{3}^{+}$ states for the three-phonon excitation of the spherical shape (the crossed dashed line for $^{112,114}$Cd). In the systematics of the Cd isotopes, the approximately parabolic dependence of the intruder $0^+$ levels provides a characteristic of the intruder structures \cite{Deleze1993a,Garrett2019,Garrett2020}. Energy systematics and collective decays thus give complementary information for the distinction of the normal states and the intruder states.

\begin{table}[tbp]
\caption{\label{tab:00}Ratios of experimental excitation energies of the normal $0^+$ states selected in Fig. \ref{fig:5}. Excitation energies are taken from Refs.~\cite{Pignanelli,Blasi,Garrett2007,Bandy,Avignone,N110,N112,N114,N106}.}
\setlength{\tabcolsep}{1.5mm}{
\begin{tabular}{ccccc}
\hline
\hline
                              \ &$^{110}$Cd  \ & $^{112}$Cd   \ &  $^{114}$Cd    \  &  $^{106}$Pd    \\
\hline
 $E_{0_{3}^{+}}$/$E_{0_{2}^{+}}$                  \ & 2.015      \ & 2.011        \ &\ {2.019}            \ & \  {2.009}           \\
\hline
 $E_{0_{4}^{+}}$/$E_{0_{2}^{+}}$                  \ & 2.324      \ & 2.340        \ &2.338            \ & \  {2.315}           \\
\hline
\hline
\end{tabular}}
\end{table}

\begin{table}[tbp]
\caption{\label{tab:1} Parameters in Eq. (\ref{eq:1}) for $^{110-114}$Cd. The energy scale $c$ is in keV; $\eta,\alpha,\beta,\gamma,\delta,\rho$ are dimensionless. The last row is the positive boson effective charge $e$ in $(\mathrm{W.u.})^{1/2}$, fixed by the experimental $B(E2;2_1^+\rightarrow0_1^+)$ value. Experimental data are taken from Refs.~\cite{Singh,Esat,N110,N112,N114}.}
\setlength{\tabcolsep}{1.2mm}{
\begin{tabular}{ccccccc}
\hline
\hline
               & operator                                                                     \ &$^{110}$Cd  \ & $^{112}$Cd   \  &  $^{114}$Cd  \\
 \hline
 $c$           &                                                                              \ & 931.43     \ & 797.85       \ & 798.36  \\
 $\eta$        &  $\hat{C}_{2}[SU(3)]$                                                        \ & 0.948      \ & 0.968        \ &0.825   \\
 $\alpha$      &  $\hat{C}_{3}[SU(3)]$                                                        \ & 1.279      \ & 1.326        \ &1.517   \\
 $\beta$       &  $\hat{C}_{2}^{2}[SU(3)]$                                                    \ & $-0.002$   \ & $-0.0025$    \ & $-0.03$ \\
 $\gamma$      &  $\hat{\Omega}$                                 \ & $-0.44$    \ & 0.1775       \ &0.465   \\
 $\delta$      &  $\hat{\Lambda}$                              \ & 0.224      \ & $-2.24$      \ & $-2.64$  \\
 $\rho$        &  $\hat{L}\cdot\hat{L}$                                                       \ & 0          \ & 0            \ & 0.00625\\
 $e$        &     $\hat{Q}$                                                                \ & 1.61437    \ & 1.55334      \ &1.40947 \\
\hline
\hline
\end{tabular}}
\end{table}

Throughout the studies below, the labels enumerate the selected normal states. With the state assignment adopted from Ref. \cite{WangCd2025}, the normal $0_2^+$ state in $^{112}$Cd corresponds to the $0_3^+$ state in the experimental ordering of Ref. \cite{Garrett2020}.

The importance of the normal-state assignments is illustrated by $^{106}$Pd \cite{Avignone,N106}. In the full experimental sequence, the energy ratio of the $0_3^+$ and $0_2^+$ states is 1.505, close to the harmonic value of $1.5$. However, the experimental $0_3^+$ and $0_4^+$ states were excluded from the normal sequence by Ref. \cite{WangPd2025}. With the experimental $0_5^+$ level identified as the normal $0_3^+$ state, $E_{0_3^+}/E_{0_2^+}$ becomes 2.009, in close agreement with the ratios 2.011--2.019 of $^{110-114}$Cd in Table \ref{tab:00}.

The experimental $0_6^+$ level in $^{106}$Pd corresponds to the normal $0_4^+$ state in Ref. \cite{WangPd2025}. The ratio $E_{0_4^+}/E_{0_2^+}$ is 2.315 in $^{106}$Pd and 2.324--2.340 in $^{110-114}$Cd. The spacing between the normal $0_3^+$ and $0_4^+$ states is thus about one third of $E_{0_2^+}$ for all four nuclei. This similarity extends the comparison with $^{106}$Pd beyond the approximate two-times relationship of the first excited normal $0^+$ states. These common features in Table \ref{tab:00} are important for confirmation of the spherical-like $\gamma$-soft spectra of $^{110-114}$Cd.

\section{Hamiltonian}

The Hamiltonian used here is as follows \cite{WangCd2025,WangPd2025}
\begin{eqnarray}
\label{eq:1}
\hat{H}&=&c\{\hat{n}_{d}+\eta[-\frac{\hat{C}_{2}[SU(3)]}{2N}+\alpha\frac{\hat{C}_{3}[SU(3)]}{2N^{2}}      \nonumber\\
&&            +\beta\frac{\hat{C}^{2}_{2}[SU(3)]}{2N^{3}}+\gamma\frac{\hat{\Omega}}{2N^{2}}+\delta\frac{\hat{\Lambda}}{2N^{3}}+\rho\hat{L}\cdot\hat{L}]\},
\end{eqnarray}
where $N$ is the total boson number, $c$ has units of energy, and the remaining parameters $\eta, \alpha, \beta, \gamma, \delta$, and $\rho$ are dimensionless.
The $d$-boson number operator $\hat n_d$, the SU(3) quadrupole operator $\hat Q$, the angular momentum operator $\hat L$, and the two higher-order interactions are defined as follows:
\begin{align}
\hat n_d&=d^\dagger\!\cdot\!\widetilde d,\\
\hat Q&=[d^\dagger\!\times\!\widetilde s+s^\dagger\!\times\!\widetilde d]^{(2)}
-\frac{\sqrt{7}}{2}[d^\dagger\!\times\!\widetilde d]^{(2)},\\
\hat L&=\sqrt{10}[d^\dagger\!\times\!\widetilde d]^{(1)},\\
\hat\Omega&=[\hat L\!\times\!\hat Q\!\times\!\hat L]^{(0)},\\
\hat\Lambda&=[(\hat L\!\times\!\hat Q)^{(1)}\!\times
(\hat L\!\times\!\hat Q)^{(1)}]^{(0)}.
\end{align}
\begin{figure}[tbp]
\includegraphics[width=\columnwidth]{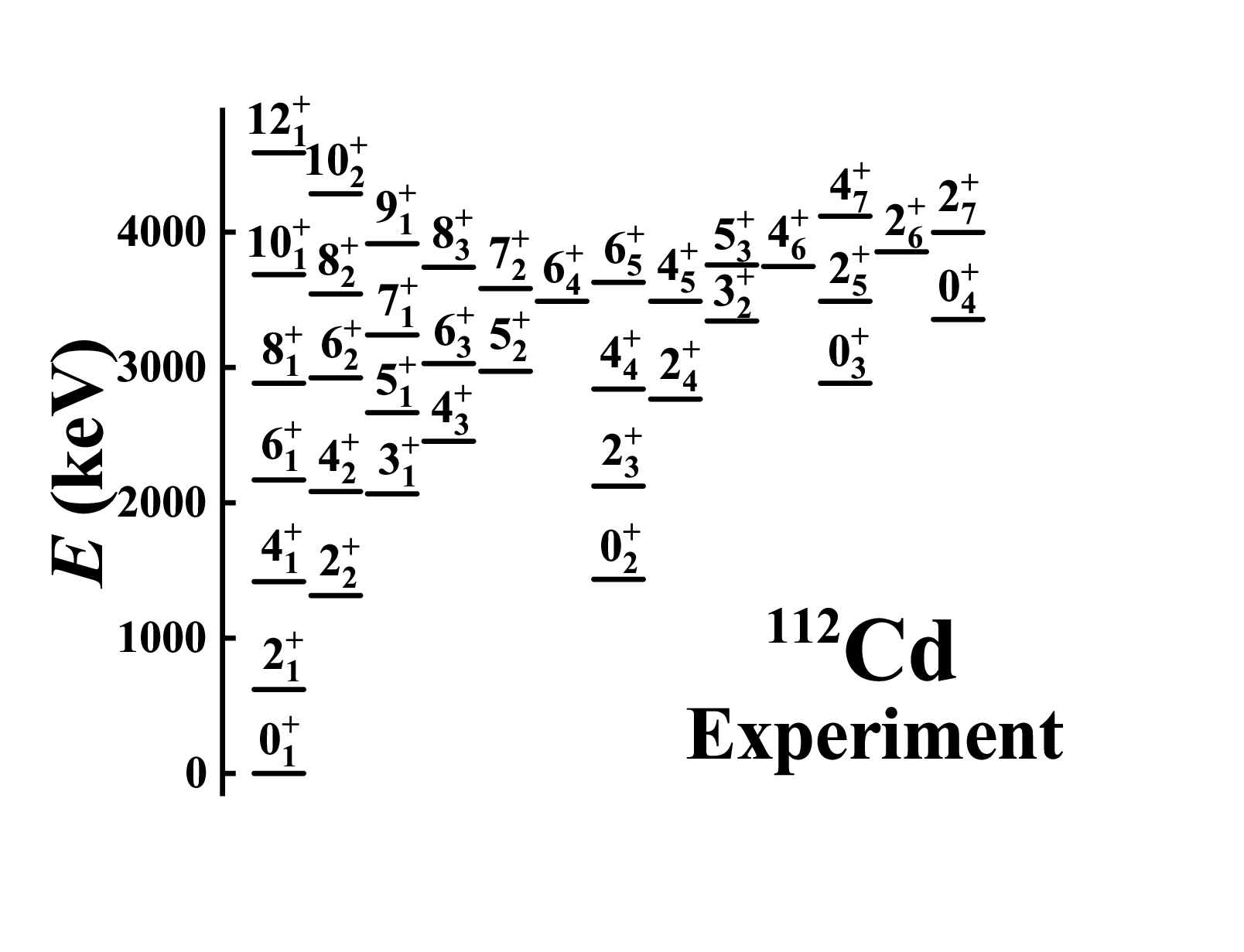}
\includegraphics[width=\columnwidth]{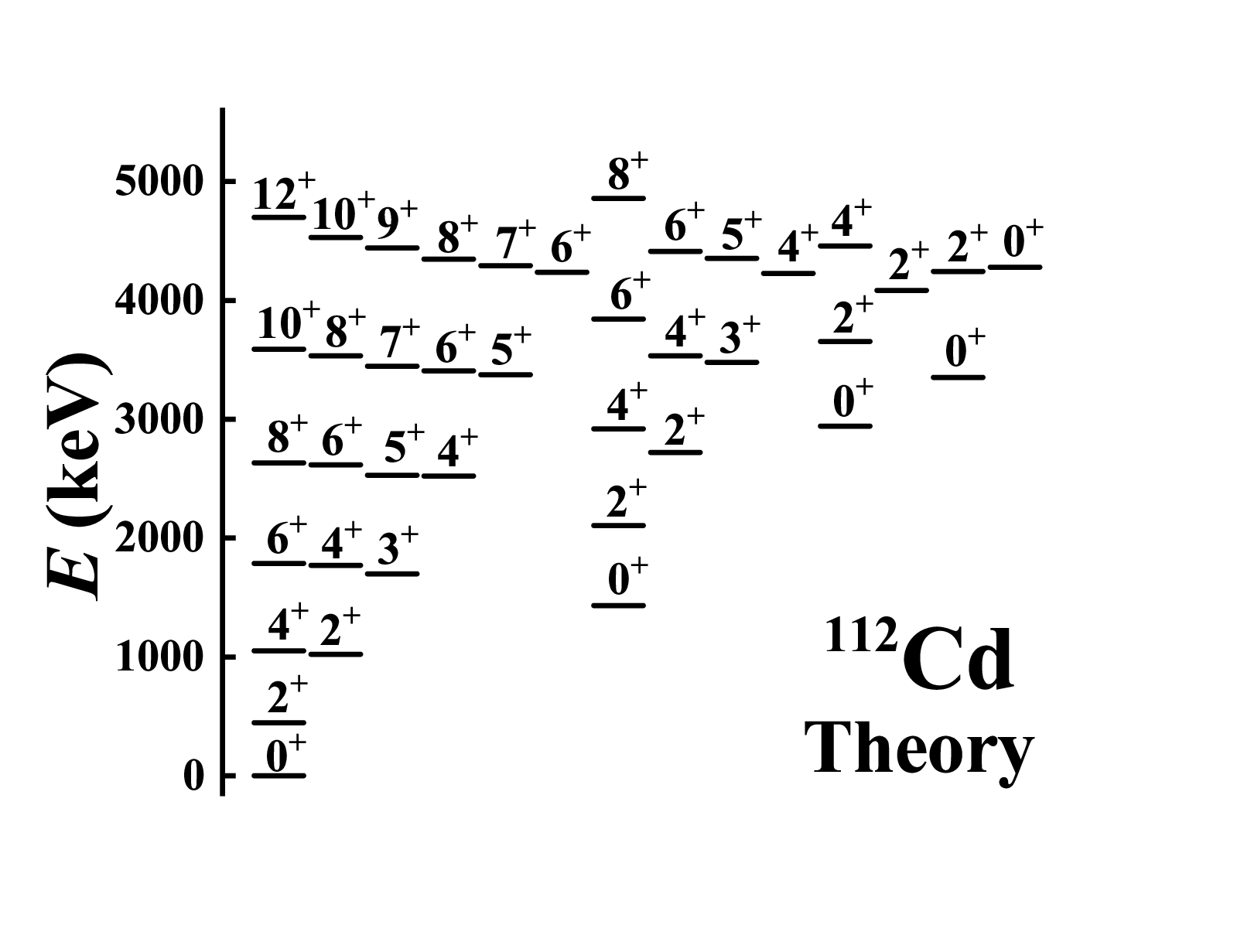}
\caption{Selected experimental (top) and calculated (bottom) normal-state spectra of $^{112}$Cd up to the $12_1^+$ state and the members of the same group. Experimental levels are taken from Refs.~\cite{Deleze1993b,Drissi,Garrett2007,N112}.}
\label{fig:112}
\end{figure}

The two interactions $\hat{\Omega}$ and $\hat{\Lambda}$ are related to the SU(3) mapping of the rigid triaxial rotor \cite{Smirnov2000,Zhang2014}.
The SU(3) second- and third-order Casimir operators can be expressed in terms of $\hat Q$ and $\hat L$ as follows~\cite{Smirnov2000,Zhang2014}:
\begin{align}
\hat C_2[SU(3)]&=2\hat Q\!\cdot\!\hat Q+\frac{3}{4}\hat L\!\cdot\!\hat L,
\label{eq:C2}\\
\hat C_3[SU(3)]&=-\frac{4\sqrt{35}}{9}
[\hat Q\!\times\!\hat Q\!\times\!\hat Q]^{(0)}
-\frac{\sqrt{15}}{2}\hat\Omega .
\label{eq:C3}
\end{align}
For an SU(3) irreducible representation $(\lambda,\mu)$, their eigenvalues are
\begin{align}
C_2(\lambda,\mu)&=\lambda^2+\mu^2+\lambda\mu+3\lambda+3\mu,\\
C_3(\lambda,\mu)&=\frac{1}{9}(\lambda-\mu)
(2\lambda+\mu+3)(\lambda+2\mu+3).
\end{align}

\begin{table}[tbp]
\caption{\label{table:112} Experimental and calculated B(E2) values in W.u. and the $Q_{2^{+}_{1}}$ value in eb for $^{112}$Cd. Experimental data are taken from Refs.~\cite{Julin,Esat,Garrett2007,N112}.}
\setlength{\tabcolsep}{0.6mm}{
\begin{tabular}{ccccccc}
\hline
\hline
  B(E2)                          &  Exp.           \ &Theory     \ & B(E2)                                \  &  Exp.       \ & Theory       \\
\hline
 $2^{+}_{1}\rightarrow0^{+}_{1}$ &  $30.31(19)$  \ & 30.31       \ & $4^{+}_{1}\rightarrow2^{+}_{1}$      \ & $63(8)$      \ & $42.25$   \\
 $2^{+}_{2}\rightarrow2^{+}_{1}$ &  $39(7)$      \ & 47.05       \ & $2^{+}_{2}\rightarrow0^{+}_{1}$      \ & $0.65(11)$   \ & $0.839$   \\
 $2^{+}_{3}\rightarrow2^{+}_{2}$ &               \ & 3.18        \ & $2^{+}_{3}\rightarrow0^{+}_{2}$      \ & $25(7)$      \ & $26.63$   \\
 $0^{+}_{2}\rightarrow2^{+}_{1}$ &  $0.0121(17)$ \ & 6.07        \ & $0^{+}_{2}\rightarrow2^{+}_{2}$      \ & $99(16)$     \ & $76.36$     \\
 $6^{+}_{1}\rightarrow4^{+}_{1}$ &               \ & 46.87       \ & $6^{+}_{1}\rightarrow4^{+}_{2}$      \ &              \ & $2.16$    \\
 $2^{+}_{3}\rightarrow4^{+}_{1}$ &               \ & 2.78        \ & $2^{+}_{3}\rightarrow2^{+}_{1}$      \ & $2.2(6)$     \ & $0.042$    \\
 $4^{+}_{2}\rightarrow4^{+}_{1}$ &  $24(8)$      \ & 24.28       \ & $4^{+}_{2}\rightarrow2^{+}_{1}$      \ & 0.9(3)       \ & $0.318$  \\
 $4^{+}_{2}\rightarrow2^{+}_{2}$ &  $58(17)$     \ & 29.44       \ & $3^{+}_{1}\rightarrow4^{+}_{1}$      \ & 25(8)        \ & $18.46$  \\
 $3^{+}_{1}\rightarrow2^{+}_{1}$ &  $1.8(5)$     \ & 0.758       \ & $3^{+}_{1}\rightarrow2^{+}_{2}$      \ & 64(18)       \ & $34.80$  \\
 $0^{+}_{3}\rightarrow2^{+}_{1}$ &               \ & 0.443       \ & $0^{+}_{3}\rightarrow2^{+}_{2}$      \ &              \ & $0.026$ \\
 \hline
 $Q_{2^{+}_{1}}$                 &  $-0.38$      \ & $-0.044$    \ &                                      \ &              \ &          \\
\hline
\hline
\end{tabular}}
\end{table}

The E2 transition operator is taken to be $\hat T(E2)=e\hat Q$. A positive boson effective charge $e$ is used for each nucleus, and its magnitude is fixed by the experimental B(E2) value of the $2_1^+\rightarrow0_1^+$ transition \cite{Singh,Esat,N110,N112,N114}. For the parameter choices in Ref. \cite{WangCd2025}, the negative coefficient of $\hat{\Omega}$ and the positive coefficient of $\hat C_2^2$ can reduce the B(E2) value of the $0_2^+\rightarrow 2_1^+$ transition and shift the $Q_{2^{+}_{1}}$ value toward the positive side. In the parameter region used here, $\hat{\Lambda}$ favors the spherical-like spectra while affecting the quadrupole moment weakly. The negative quadrupole moment and the relative E2 transition strengths therefore constrain the parameters together.

\section{Results}

Table \ref{tab:1} lists the parameters used for fitting $^{110-114}$Cd. The boson numbers are $N=7$, 8, and 9 respectively. The energies of the selected normal $0^+$ states, especially the approximate two-times relationship between the $0_{2}^{+}$ and $0_{3}^{+}$ states, are used as strict constraints on these fits. The quality of the fit is then judged primarily from the overall spectral shape: the relative positions of consecutive members in a band, the position of that band with respect to the neighboring sequences, and the repeated group pattern at higher excitation.

\subsection{$^{112}$Cd}

Fig. \ref{fig:112} shows the selected experimental and calculated normal state spectra up to the $12_{1}^{+}$ state. In both panels the $4_1^+$ and $2_2^+$ states lie close to the first excited normal $0^+$ state. The next group contains the $6_1^+$, $4_2^+$, $3_1^+$, and $2_3^+$ states, while the normal $0_3^+$ state appears in the third group containing the $8_1^+$ state. In $^{106}$Pd \cite{WangPd2025}, the level groups up to the $10_{1}^{+}$ state were compared, but the positions of three members with spins $8$, $7$, and $6$ in the group containing the $10_1^+$ state were inferred from the band pattern. In $^{112}$Cd, experimental counterparts are available for all ten members of the fourth group in the selected scheme. Of the fifth-group members listed in Sec.~II, only the $8_4^+$, $6_6^+$, and $0_5^+$ states lack counterparts in the selected experimental panel. The clearest correspondence is seen in the sequence of the $10_1^+$, $8_2^+$, $7_1^+$, $6_3^+$, and $5_2^+$ states, which descends in the same order in both panels of Fig. \ref{fig:112}. The $12_1^+$, $10_2^+$, $9_1^+$, $8_3^+$, and $7_2^+$ levels in the fifth group follow the same descending pattern. As shown in Fig.~\ref{fig:112}, the fit faithfully reproduces the experimental trapezoidal pattern, with exact agreement in the ordering of the five levels within each sequence. Overall, the experimental and calculated spectra exhibit the same grouping as the reference spectra in Fig. \ref{fig:3}. Thus $^{112}$Cd provides the most complete test of the existence of the spherical-like $\gamma$-soft spectra.

\begin{figure}[tbp]
\includegraphics[width=\columnwidth]{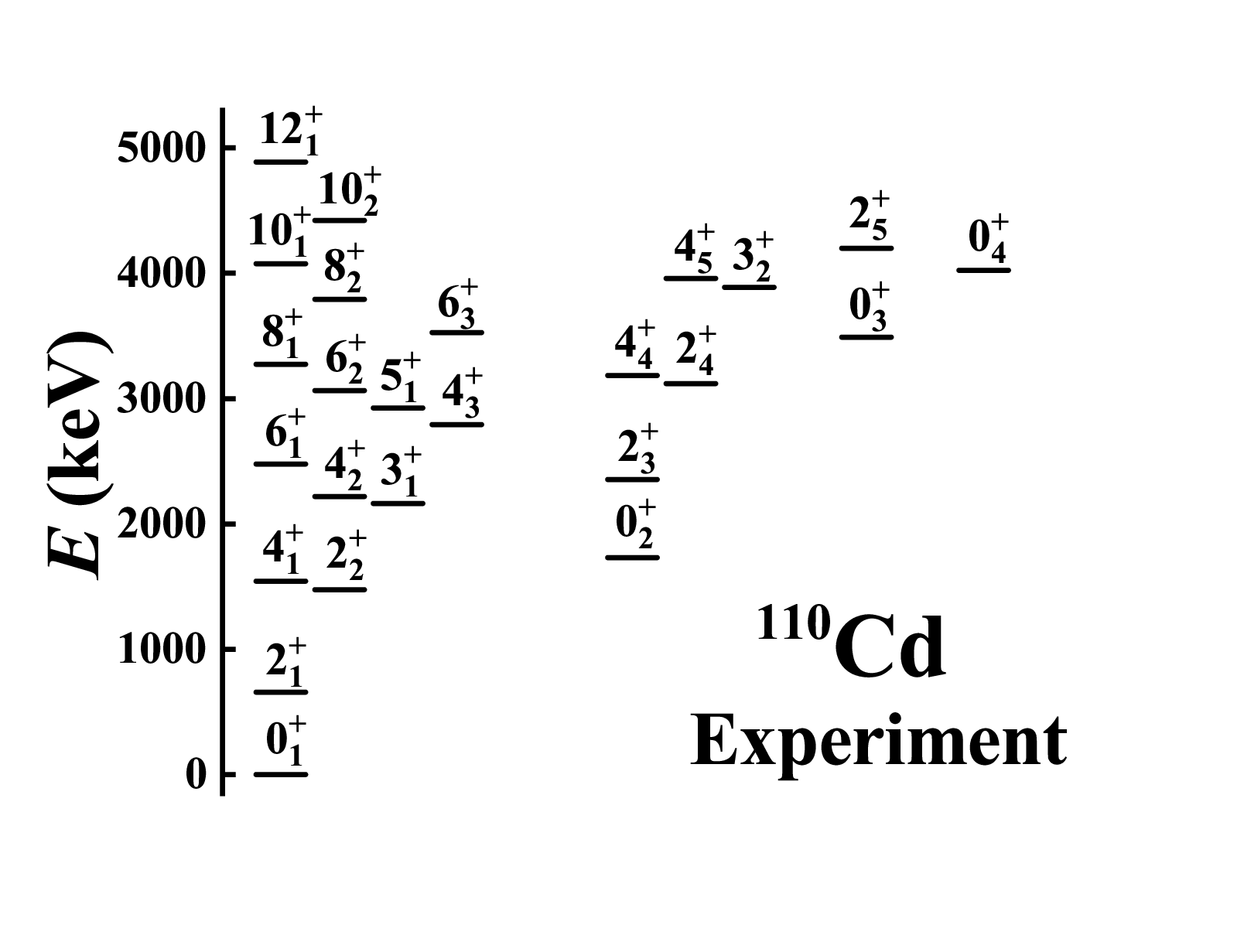}
\includegraphics[width=\columnwidth]{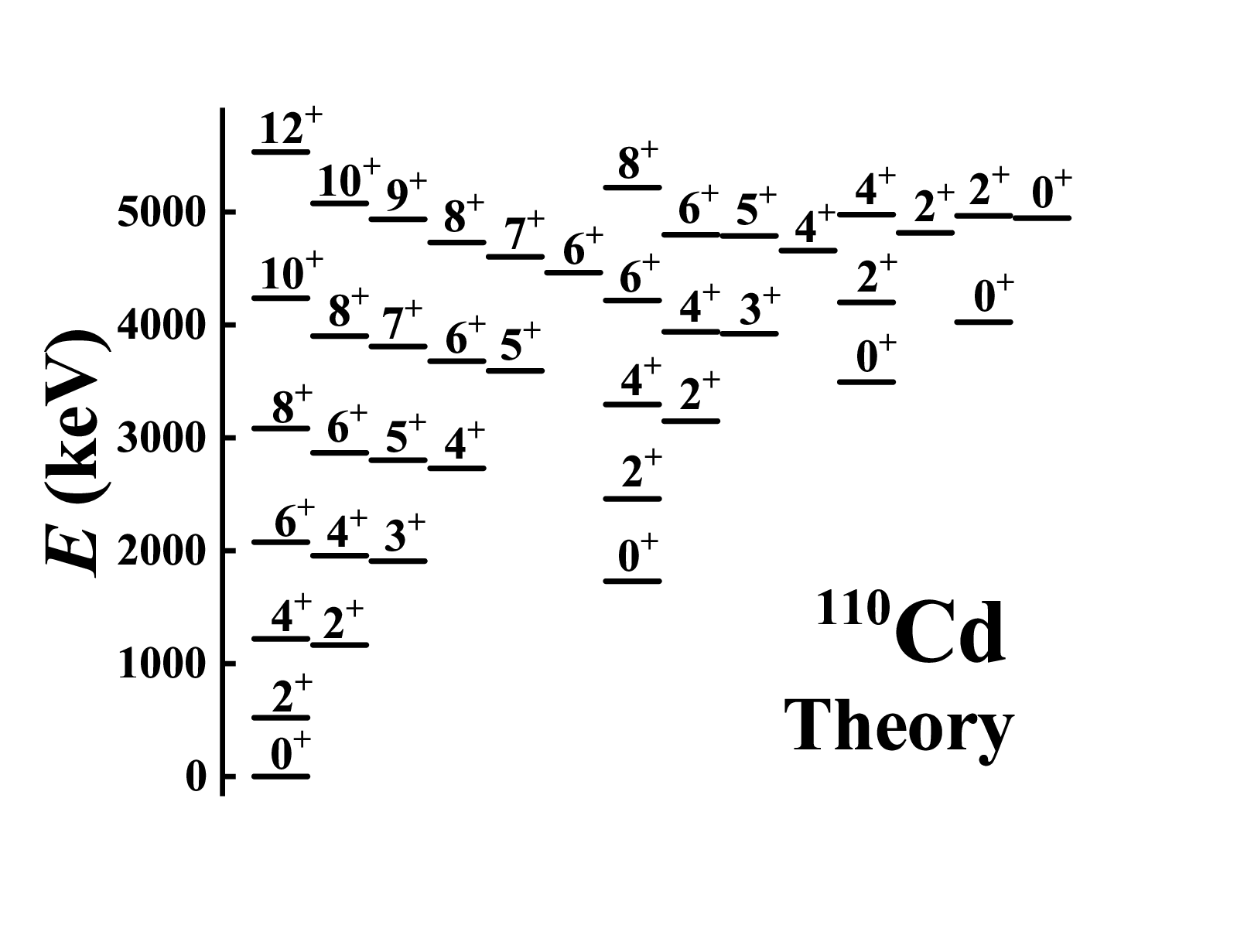}
\caption{Selected experimental (top) and calculated (bottom) normal state spectra of $^{110}$Cd up to the $12_1^+$ state and the members of the same group. Experimental levels are taken from Refs.~\cite{Kern,Pignanelli,Blasi,Garrett2012,N110}.}
\label{fig:110}
\end{figure}

The low-lying experimental and calculated B(E2) values for $^{112}$Cd are shown in Table \ref{table:112}. For several strong transitions, the theoretical and experimental values are in very good agreement. Both the $3_1^+$ and $4_2^+$ states have larger $B(E2)$ values to the $2_2^+$ state than to the $2_1^+$ state, as observed. For the $2_3^+\rightarrow0_2^+$ transition, the calculated value 26.63 W.u. agrees with the measured 25(7) W.u.
The two transitions from the normal $0_2^+$ state provide a more stringent test. In the spherical vibrator, the strength of the $0_2^+\rightarrow 2_1^+$ transition is nearly the same as that of the $4_{1}^{+}\rightarrow 2_{1}^{+}$ transition. Configuration mixing may need to be taken into account to explain the remaining small differences between the calculated and measured $B(E2)$ values.

\begin{table}[tbp]
\caption{\label{table:110} Experimental and calculated B(E2) values in W.u. and the $Q_{2^{+}_{1}}$ value in eb for $^{110}$Cd. Experimental data are taken from Refs.~\cite{Garrett2012,Corm,Esat,N110}.}
\setlength{\tabcolsep}{0.6mm}{
\begin{tabular}{ccccccc}
\hline
\hline
  B(E2)                          &  Exp.          \ &Theory        \ & B(E2)                                \  &  Exp.               \ &Theory       \\
\hline
 $2^{+}_{1}\rightarrow0^{+}_{1}$ &  27.0(8)     \ & 27.0           \ & $4^{+}_{1}\rightarrow2^{+}_{1}$      \ & 42(9)                 \ & $37.03$   \\
 $2^{+}_{2}\rightarrow2^{+}_{1}$ &  30(5)       \ & 42.24          \ & $2^{+}_{2}\rightarrow0^{+}_{1}$      \ & 1.35(20)              \ &$0.895$   \\
 $2^{+}_{3}\rightarrow2^{+}_{2}$ &  $0.7^{+0.5}_{-0.6}$ \ & 3.02   \ & $2^{+}_{3}\rightarrow0^{+}_{2}$      \ & 24.2(22)              \ &$24.41$   \\
 $0^{+}_{2}\rightarrow2^{+}_{1}$ &  $<7.9$     \ & 6.19            \ & $0^{+}_{2}\rightarrow2^{+}_{2}$      \ & $<1680$           \ &$63.62$     \\
 $6^{+}_{1}\rightarrow4^{+}_{1}$ &  40(30)     \ & 39.77           \ & $6^{+}_{1}\rightarrow4^{+}_{2}$      \ &$<5$               \ &$2.76$    \\
 $2^{+}_{3}\rightarrow4^{+}_{1}$ &  $<5$   \ & 2.81            \ & $2^{+}_{3}\rightarrow2^{+}_{1}$      \ & $2.8^{+0.6}_{-1.0}$   \ &$0.006$    \\
 $4^{+}_{2}\rightarrow4^{+}_{1}$ &  $12^{+4.0}_{-6.0}$  \ & 23.37  \ & $4^{+}_{2}\rightarrow2^{+}_{1}$      \ & $0.2^{+0.06}_{-0.09}$ \ & $0.496$  \\
 $4^{+}_{2}\rightarrow2^{+}_{2}$ &  $32^{+10}_{-14}$    \ & 24.68  \ & $3^{+}_{1}\rightarrow4^{+}_{1}$      \ &$5.9^{+1.8}_{-4.6}$    \ & $15.09$  \\
 $3^{+}_{1}\rightarrow2^{+}_{1}$ &  $1.1^{+0.3}_{-0.8}$ \ & 0.856  \ & $3^{+}_{1}\rightarrow2^{+}_{2}$      \ &$32^{+8}_{-24}$        \ & $32.08$  \\
 $0^{+}_{3}\rightarrow2^{+}_{1}$ &              \ & 0.308          \ & $0^{+}_{3}\rightarrow2^{+}_{2}$      \ &                       \ & $0.021$ \\
 \hline
 $Q_{2^{+}_{1}}$                 &  -0.40       \ & $-0.073$       \ &                                      \ &                       \ &           \\
\hline
\hline
\end{tabular}}
\end{table}

\subsection{$^{110}$Cd and $^{114}$Cd}

\begin{figure}[tbp]
\includegraphics[width=\columnwidth]{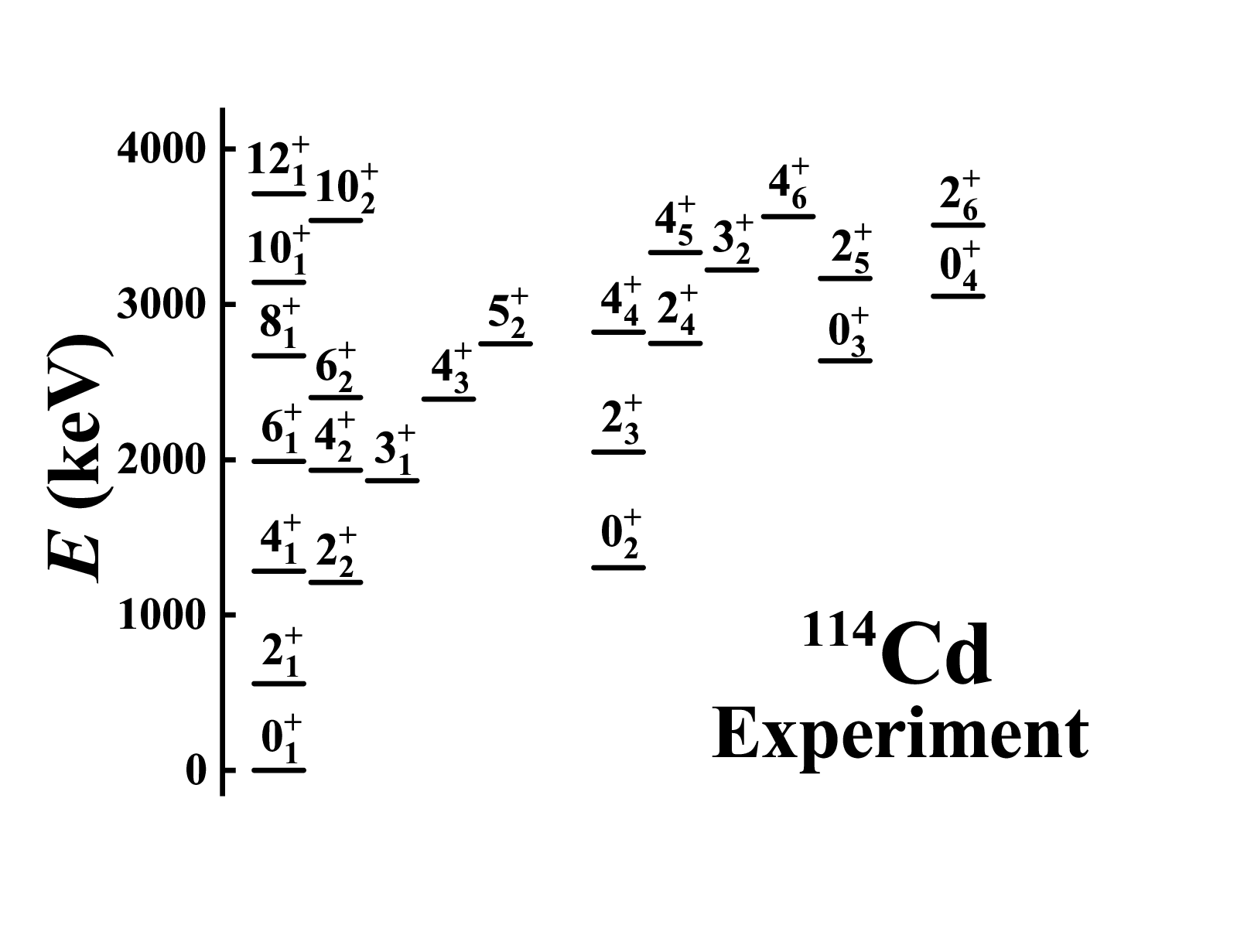}
\includegraphics[width=\columnwidth]{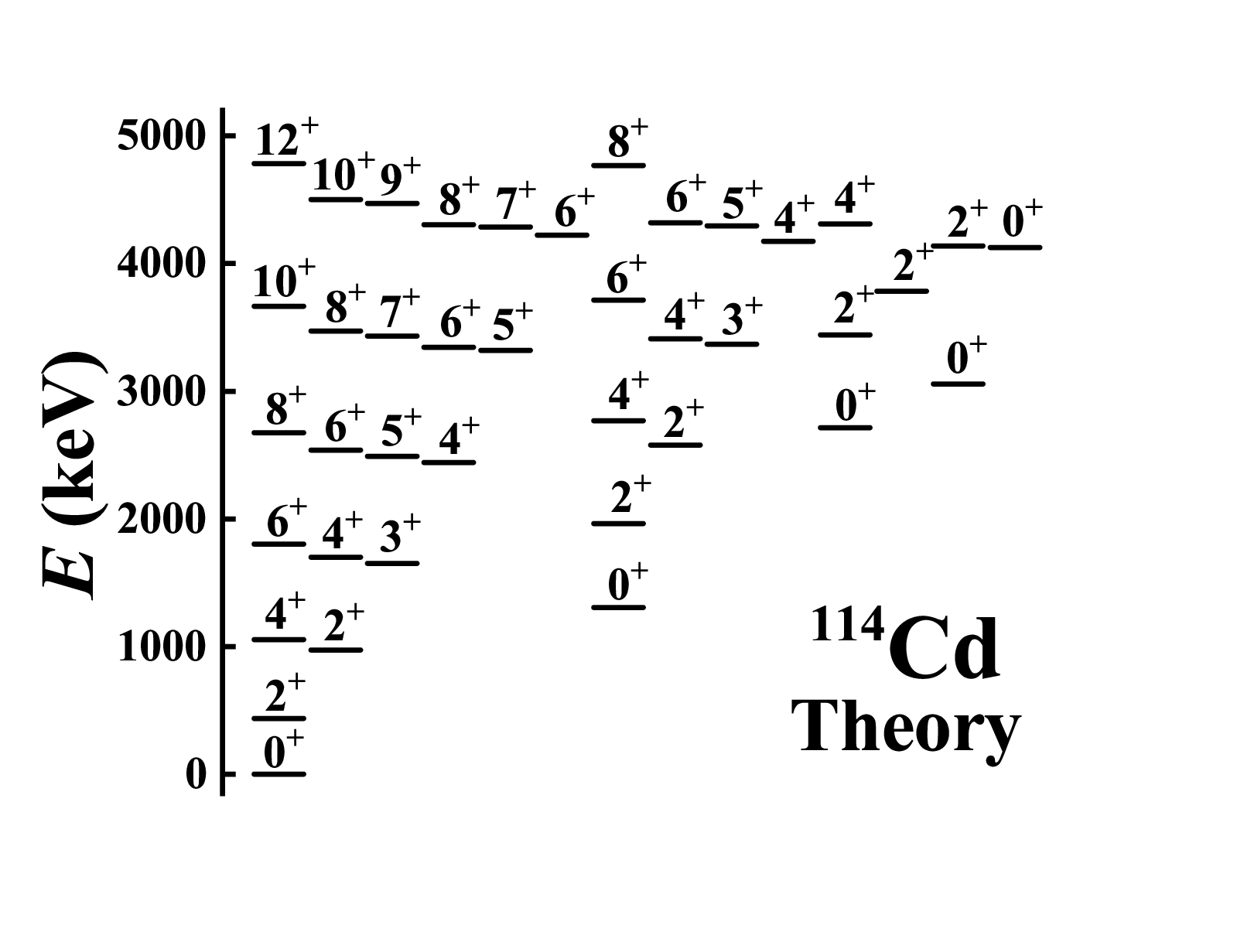}
\caption{Selected experimental (top) and calculated (bottom) normal-state spectra of $^{114}$Cd up to the $12_1^+$ state and the members of the same group. Experimental levels are taken from Refs.~\cite{Buforn,Bandy,N114}.}
\label{fig:114}
\end{figure}

The spectra of the adjacent nuclei $^{110}$Cd and $^{114}$Cd test whether the same spherical-like $\gamma$-soft spectra remain. Figs. \ref{fig:110} and \ref{fig:114} show the fitting results up to the $12_{1}^{+}$ state. Fewer experimental counterparts are available in the higher groups of these two nuclei. Nonetheless, overall, the patterns are consistent with those of the spherical-like $\gamma$-soft spectra.

In $^{110}$Cd, the successive decrease in energy from the $8_1^+$ state to the $6_2^+$ and $5_1^+$ states, and then to the $4_3^+$ state is reproduced. The same ordering is found for the available $10_1^+$, $8_2^+$, and $6_3^+$ states in the next group. In $^{114}$Cd, the observed ordering of the $6_1^+$, $4_2^+$, and $3_1^+$ states is retained, as is that of the $8_1^+$, $6_2^+$, and $4_3^+$ states. The upper part of the spectrum is more compressed experimentally.

\begin{table}[tbp]
\caption{\label{table:114} Experimental and calculated B(E2) values in W.u. and the $Q_{2^{+}_{1}}$ value in eb for $^{114}$Cd. Experimental data are taken from Refs.~\cite{Julin,Fahlander,Bandy,Esat,N114}.}
\setlength{\tabcolsep}{0.6mm}{
\begin{tabular}{ccccccc}
\hline
\hline
  B(E2)                          &  Exp.          \ &Theory      \ & B(E2)                                \  &  Exp.        \ &Theory       \\
\hline
 $2^{+}_{1}\rightarrow0^{+}_{1}$ &  31.1(19)     \ & 31.1        \ & $4^{+}_{1}\rightarrow2^{+}_{1}$      \ & 62(4)          \ & $44.32$   \\
 $2^{+}_{2}\rightarrow2^{+}_{1}$ &  22(6)        \ & 48.19       \ & $2^{+}_{2}\rightarrow0^{+}_{1}$      \ & 0.48(6)        \  &$0.763$   \\
 $2^{+}_{3}\rightarrow2^{+}_{2}$ &  $<1.9$       \ & 3.73        \ & $2^{+}_{3}\rightarrow0^{+}_{2}$      \ & 17(5)             \  &$27.93$   \\
 $0^{+}_{2}\rightarrow2^{+}_{1}$ &  0.0026(4)    \ & 7.08        \ & $0^{+}_{2}\rightarrow2^{+}_{2}$      \ & 127(16)        \ &$83.95$     \\
 $6^{+}_{1}\rightarrow4^{+}_{1}$ &  119(15)      \ & 51.57       \ & $6^{+}_{1}\rightarrow4^{+}_{2}$      \ &                \ &$3.02$    \\
 $2^{+}_{3}\rightarrow4^{+}_{1}$ &               \ & 3.59        \ & $2^{+}_{3}\rightarrow2^{+}_{1}$      \ &                \ &$0.082$    \\
 $4^{+}_{2}\rightarrow4^{+}_{1}$ &               \ & 25.87       \ & $4^{+}_{2}\rightarrow2^{+}_{1}$      \ &               \  & $0.126$  \\
 $4^{+}_{2}\rightarrow2^{+}_{2}$ &               \ & 31.63       \ & $3^{+}_{1}\rightarrow4^{+}_{1}$      \ &               \  & $17.85$  \\
 $3^{+}_{1}\rightarrow2^{+}_{1}$ &               \ & 0.700       \ & $3^{+}_{1}\rightarrow2^{+}_{2}$      \ &               \  & $34.70$  \\
 $0^{+}_{3}\rightarrow2^{+}_{1}$ &               \ & 0.535       \ & $0^{+}_{3}\rightarrow2^{+}_{2}$      \ &                \  & $0.067$ \\
 \hline
 $Q_{2^{+}_{1}}$                 &  $-0.35$      \ & -0.043      \ &                                      \ &                \  &         \\
\hline
\hline
\end{tabular}}
\end{table}

\begin{figure}[tbp]
\includegraphics[width=\columnwidth]{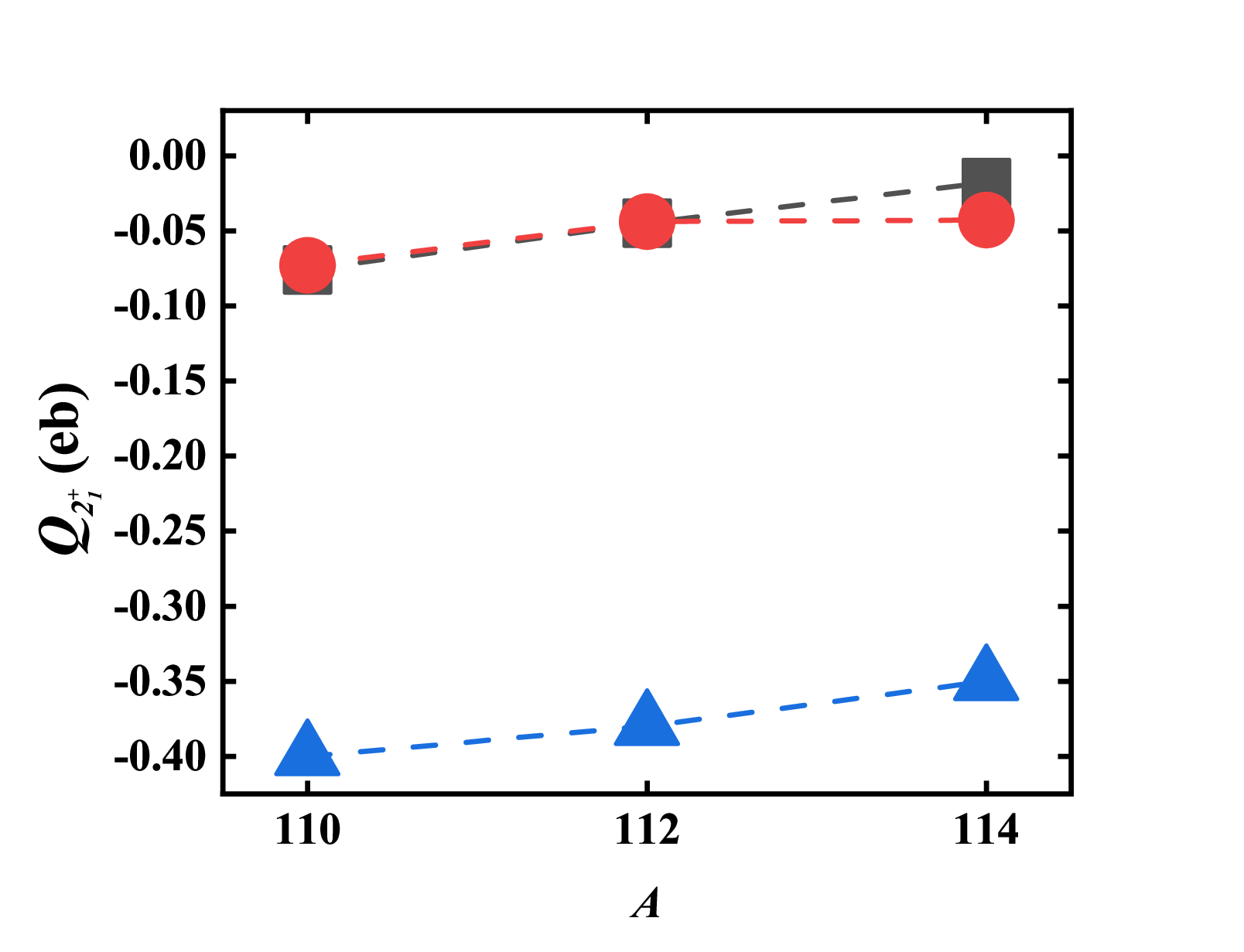}
\caption{Experimental and calculated $Q_{2_{1}^{+}}$ values for $^{110-114}$Cd. Experimental data are taken from Refs.~\cite{Esat,N110,N112,N114}.}
\label{fig:normal}
\end{figure}

Several B(E2) values of $^{110}$Cd and $^{114}$Cd in Tables \ref{table:110} and \ref{table:114} are well reproduced. The $2_3^+\rightarrow0_2^+$ transition strength in $^{110}$Cd is calculated to be 24.41 W.u., close to the measured 24.2(22) W.u.. Both calculated strengths for the transitions from the $3_1^+$ state to the $2_2^+$ and $2_1^+$ states lie within the experimental uncertainties of $32^{+8}_{-24}$ and $1.1^{+0.3}_{-0.8}$ W.u., respectively. Only upper limits are available for the two transitions from the $0_2^+$ state, so their relative strengths cannot be established experimentally. In $^{114}$Cd, the calculated $B(E2;0_2^+\rightarrow2_2^+)$ value exceeds the $B(E2;0_2^+\rightarrow2_1^+)$ value, as observed, although the latter is again overestimated. Along the ground band, the measured $B(E2;6_1^+\rightarrow4_1^+)$ reaches 119(15) W.u., more than twice the calculated 51.57 W.u.. The increase of the ground band transition strength up to the $6_1^+$ state is therefore underestimated.

Thus the collective nature of $^{110}$Cd and $^{114}$Cd is also consistent with the spherical-like $\gamma$-softness.

\subsection{Quadrupole moment $Q_{2_{1}^{+}}$}

Fig. 9 presents the calculated electric quadrupole moment $Q_{2_{1}^{+}}$ of $^{110-114}$Cd. The absolute values differ significantly from the actual experimental data. This is within our expectations. These values are in close agreement with the previous theoretical calculations in Ref. \cite{WangCd2025}.  The quadrupole moment is sensitive to configuration mixing, which can induce a difference of 0.3 eb \cite{Leviatan2018,Gavrielov2023}. In this paper, the intruder states are not considered. The energy levels of the normal states are determined up to the $12_{1}^{+}$ state. This lays the groundwork for the subsequent discussion of configuration mixing, since this collective structure represents a new type, and further details need to be understood. Once configuration mixing is taken into account, it can be considered that the resulting value is consistent with the experimental results.

In Ref. \cite{WangCd2025}, the absolute magnitude of the electric quadrupole moment $Q_{2_{1}^{+}}$ decreases as the boson number increases. This evolutionary trend is actually highly anomalous and occurs only in our studies.

\section{Brief discussions}

Fig. \ref{fig:2} summarizes the approximate locations of the three fits of $^{110-114}$Cd in the SU3-IBM shape triangle. The red horizontal line indicates the upper range conventionally associated with the spherical shape. The three fitted points are all below it and near the typical spherical-like $\gamma$-soft point. The calculations retain the same normal $0^+$ states and recurrent descending groups, thus confirming the spherical-like $\gamma$-softness in $^{110-114}$Cd. The same interpretation was proposed for $^{106}$Pd in Ref.~\cite{WangPd2025}.

The calculations provide a broader test than the study of low-lying states in Ref. \cite{WangCd2025}. In $^{110,112,114}$Cd, the overall trapezoidal pattern of the higher groups is reproduced together with the displacement of the normal $0_3^+$ state above the group containing the $6_1^+$ state.

In all three Cd isotopes and in $^{106}$Pd, nearly the same energy ratios are found for the first three excited normal $0^+$ states (Table~\ref{tab:00}). Taken together with the ordering of the higher levels and the relative E2 strengths in Cd, these results strongly support spherical-like $\gamma$-soft normal spectra in all four nuclei and rule out a simple spherical harmonic vibrator.

\section{Conclusion}

The newly proposed spherical-like $\gamma$-soft spectra are explored to describe the normal states of $^{110-114}$Cd up to selected higher-lying states, including the $12_1^+$ state and the other members of the same group. This work follows the spherical-like $\gamma$-soft interpretation developed in the previous studies and is the first paper to fully resolve the Cd puzzle.

The central result is the simultaneous description of the normal $0^+$ states with the approximate two-times relationship between the energies of the $0_{2}^+$ and $0_{3}^{+}$ states and the overall level profile. The related members in the same group form the descending, trapezoidal staircases in the experimental schemes, and the calculations reproduce the multigroup structure. $^{112}$Cd provides the most extensive evidence, and the neighboring nuclei $^{110}$Cd and $^{114}$Cd retain the same main pattern. This nearly perfect fitting up to the $12_{1}^{+}$ state gives confirmative support to the new spherical-like $\gamma$-soft excitation spectra of $^{110-114}$Cd.

In accordance with the earlier studies in the Cd and Pd nuclei, configuration mixing is expected to improve the calculated strengths of E2 transitions and the spectroscopic quadrupole moments. The effects of configuration mixing will be investigated in future work.

\linespread{0.91}\selectfont

\end{document}